\documentclass[aps,prl,twocolumn,superscriptaddress,nofootinbib,floatfix]{revtex4-2}
\usepackage{amsmath,amssymb,graphicx,bm,xcolor}
\usepackage[colorlinks=true,linkcolor=black,citecolor=black,urlcolor=black]{hyperref}

\newcommand{\FidSeventeen}{1.6\times10^{-26}}

\newcommand{\ProgSeventeen}{3.1\times10^{-30}}

\newcommand{\SKgainBench}{3\times10^{4}}

\newcommand{\SKgainBenchP}{5\times10^{3}}
\newcommand{\MRetNom}{(1.4\text{--}1.8)\times10^{14}}
\newcommand{\MRetFull}{(0.7\text{--}3.6)\times10^{14}}

\newcommand{\EtaFid}{120}

\newcommand{\EtaCoef}{0.76}

\newcommand{\Kmag}{3.2\times10^{13}}

\newcommand{\ReachFidFrac}{1\times10^{-10}}
\newcommand{\ReachConsFrac}{1\times10^{-8}}

\begin{document}

\title{The coldest neutron star bounds the flux of grand-unified magnetic monopoles}

\author{Bharat Kumar}
\email{kumarbh@nitrkl.ac.in}
\affiliation{Department of Physics and Astronomy, National Institute of Technology, Rourkela 769008, India}

\date{\today}

\begin{abstract}
Magnetic monopoles that catalyze nucleon decay heat the stars that retain them. We use the ultraviolet luminosity limit of PSR J2144$-$3933 to constrain their Galactic flux. At $10^{10}$ GeV the stellar dipole increases the surface impact rate by about two orders of magnitude, but the heating bound at this mass depends on long-term retention. At $10^{17}$ GeV, if the captured monopoles survive, a flux at the extended Parker bound requires a catalysis rate eight to ten orders of magnitude below the reference strong-interaction rate.
\end{abstract}

\maketitle

\textit{Introduction}---Magnetic monopoles arise in unified gauge theories \cite{tHooft1974,Polyakov1974}, and in models with Callan-Rubakov catalysis their cross section for nucleon decay is of strong-interaction size \cite{Rubakov1981,Callan1982},
\begin{equation}
M+p\to M+e^++\pi^0,\qquad M+n\to M+e^++\pi^- .
\label{eq:cr}
\end{equation}
At a core nucleon density of $3\times10^{38}$ cm$^{-3}$ and a rate coefficient $\langle\sigma v\rangle=3\times10^{-18}$ cm$^3$ s$^{-1}$, one monopole destroys about $10^{21}$ nucleons per second. If a neutron star (NS) captures and retains such monopoles, the decay energy heats it, and its luminosity bounds the monopole flux \cite{Kolb1982,Dimopoulos1982,Freese1983,Harvey1984}. The same reasoning applies to white dwarfs \cite{Freese1984,FreeseKrasteva1998} and to the Sun, where Super-Kamiokande searches for the neutrinos from catalysis \cite{SuperK2012}.

The NS heating calculations treat the capture as purely gravitational \cite{FreeseKrasteva1998,Mukhopadhyay2026}, assign one speed to all monopoles of a given mass, and place the captured monopoles at the center of the star. For light monopoles the exterior dipole changes the interception area, and forces inside the star can keep a captured monopole away from the center. A monopole of magnetic charge $g=e/2\alpha$ in the dipole field of a pulsar moves in the potential $U=g\mu\cos\theta/r^2$. At the magnetic poles of PSR J2144$-$3933 the magnitude of this potential is $gB_dR\simeq\Kmag$ GeV. For the benchmark Galactic kinetic energy $E_G=2\times10^{11}$ GeV \cite{Turner1982,Kobayashi2023,Mukhopadhyay2026}, the stellar field therefore dominates the trajectories of monopoles lighter than $\sim10^{14}$ GeV. Kolb and Turner pointed out that the field could deflect such monopoles before they reach the surface \cite{KolbTurner1984}. Inside the star, the field and the flux tubes of a superconducting core decide where a light monopole comes to rest.

\begin{figure}[t]
\includegraphics[width=\columnwidth]{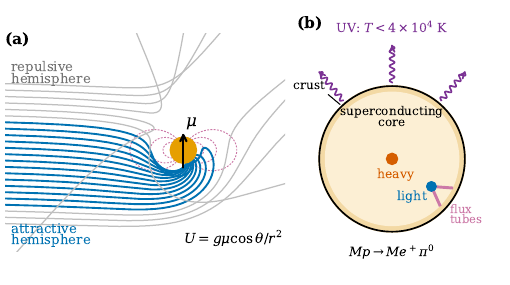}
\caption{(a) Trajectories of monopoles ($g>0$) arriving from the left in the meridional plane of the dipole, integrated in the dipole field alone for an illustrative $gB_dR/pv=12$; for J2144 this ratio is $\sim10^2$ for relativistic monopoles. For this beam the captured impact parameters lie in $-4.1R<b<2.8R$ (blue), and the captured monopoles land on the hemisphere where $U<0$; the others are deflected (grey). Without the field only those aimed within one radius would hit. Dashed: dipole field lines. Monopoles of the opposite charge see the mirror image. (b) In the illustrated residence model a heavy monopole settles near the center, and two outward-directed proton flux tubes pull a light monopole toward the crust-core interface. The catalysis heat leaves as surface photons, which the ultraviolet limit on J2144 bounds.}
\label{fig:sketch}
\end{figure}

In this Letter we compute the catalysis heating of PSR J2144$-$3933 (J2144) and the bound it gives. The star has a characteristic age of 333 Myr, and Hubble Space Telescope images in the far ultraviolet bound its surface temperature to $T<4.2\times10^4$ K \cite{Guillot2019}, which makes it a calorimeter for internal heating \cite{McKeen2021,BramanteRaj2024,Bose2026ghosts}. We evaluate the flux bound for seven equations of state (EOSs). We give the bound from capture by the neutron star alone and then examine the additional contribution from its main-sequence progenitor. Figure~\ref{fig:sketch} summarizes the picture. We use units with $\hbar=c=k_B=G=1$. The formalism and the numerical checks are in the Supplemental Material (SM) \cite{SM}, which includes Refs.~\cite{Read2009,Gudmundsson1983,YakovlevPethick2004,Ofengeim2017,Schaller1992,Goldreich1969,Cardelli1989,LattimerSchutz2005,Ahlen1982,Abramkin2021}.

\textit{Model}---We relate the incident monopole flux to the stellar luminosity by calculating the heat released per retained monopole and the number that accumulate. A monopole at radius $r_M$ destroys nucleons at the local rate $n_N(r_M)\langle\sigma v\rangle$ per unit proper time, where $n_N=n_n+n_p$. The decay products thermalize in the core: the charged pion is absorbed on nucleon pairs long before it decays, and the positron annihilates. Each destroyed baryon therefore releases its chemical potential $\mu_B=(\varepsilon+P)/n_B$. A cold star in hydrostatic and $\beta$ equilibrium obeys the Tolman-Klein condition $e^{\Phi}\mu_B=\text{const}$ \cite{Tolman1930,Klein1949}, so the energy that reaches infinity per destroyed baryon,
\begin{equation}
\mu_\infty=e^{\Phi(r)}\mu_B(r)=\mu_s\sqrt{1-2M/R},
\label{eq:muinf}
\end{equation}
with $\mu_s$ the chemical potential of iron at zero pressure, does not depend on where the monopole sits. The luminosity at infinity from $N_M$ monopoles is
\begin{equation}
L_\infty=f\,N_M\,e^{\Phi(r_M)}\,n_N(r_M)\,\langle\sigma v\rangle\,\mu_\infty ,
\label{eq:Linf}
\end{equation}
where $f\le1$ is the fraction not lost to neutrinos. Each destroyed baryon supplies the same energy $\mu_\infty$ at infinity. The heating power still depends on depth because the local nucleon density sets the decay rate and $e^{\Phi(r_M)}$ converts that rate to the observer's time. At our reference catalysis rate and for full energy deposition, each monopole at the center of J2144 releases $\sim10^{18}$ erg s$^{-1}$, so about $10^9$ monopoles would supply its whole luminosity limit; over the age of the star they destroy only $\sim10^{-11}$ of its baryons.

To determine how many monopoles accumulate, we first calculate the rate of surface interception. In the Schwarzschild exterior, a monopole with asymptotic speed $w$ relative to the star reaches the surface for $b<b_{\max}(w)$, where
\begin{equation}
b_{\max}^2(w)=\frac{r_{\rm eff}^2}{\gamma^2w^2}\left[\frac{\gamma^2}{1-2M/r_{\rm eff}}-1\right],
\label{eq:bmax}
\end{equation}
with $\gamma=(1-w^2)^{-1/2}$ and $r_{\rm eff}=\max(R,r_c)$, where $r_c$ is the radius of the unstable circular orbit (SM Eq.~(S11)). A monopole that crosses the surface loses energy to degenerate electrons. For our adopted drag law, the energy lost along a diameter exceeds the largest incident kinetic energy in our models by more than three orders of magnitude. In the straight-chord model, more than 95\% of the monopoles that strike the surface stop on their first passage (SM Eq.~(S15)). Monopoles bound to the Galaxy move with the halo, Galactic fields accelerate them, and the star moves through the halo. For an intensity $F_M$ defined in the halo frame, the capture rate is
\begin{equation}
\dot N_M=4\pi^2\,\eta\,\frac{\langle(\gamma_w/\gamma_u)\,w\,b_{\max}^2(w)\,f_s(w)\rangle}{\langle u\rangle}\,F_M ,
\label{eq:capture}
\end{equation}
where $u$ and $w$ are the halo-frame and relative speeds, related by relativistic velocity composition, $\gamma_w/\gamma_u$ converts the density of each stream to the stellar frame, $f_s$ is the stopped fraction and $\eta$ is the magnetic focusing factor. For a single speed and a star at rest Eq.~\eqref{eq:capture} reduces to the normalization of Ref.~\cite{FreeseKrasteva1998} (SM Eq.~(S10)).

The focusing factor $\eta$ is the ratio of the angle-averaged capture cross sections with and without the dipole field. For either sign of $g$, $U$ is negative over one magnetic hemisphere. We obtain $\eta$ by integrating relativistic trajectories in the dipole field and the gravity of the star, with the dipole moment from the spin-down of J2144 (SM Eq.~(S20)). For the relativistic trajectories a fit gives
\begin{equation}
\eta-1\simeq\EtaCoef\,\frac{gB_dR}{pv},
\label{eq:eta}
\end{equation}
the analog of gravitational focusing, $2Mm_M/Rpv$, with the magnetic energy in place of the gravitational one. The scaling has a simple origin: the field gives a monopole of impact parameter $b$ a transverse impulse of order $g\mu/(vb^2)$, which bends it strongly when $b^2\lesssim g\mu/pv=(gB_dR/pv)R^2$. The trajectories determine the coefficient in Eq.~\eqref{eq:eta}. Monopoles approaching from either side of the equator can strike the attractive hemisphere. Relativistic trajectories can reach the star from impact parameters of order $10R$, where the dipole dominates the field. In the quadrupole and offset-dipole configurations we tested, $\eta$ changes by at most about ten percent, about twice the statistical error. We infer the reference dipole moment from the spin-down, with the torque model in the SM.

Equation~\eqref{eq:eta} sets the shape of the bound at low mass. The area over which monopoles strike the star is
\begin{equation}
\sigma_{\rm hit}=\pi b_{\max}^2\,\eta\simeq\pi b_{\max}^2\left(1+\EtaCoef\,\frac{gB_dR}{pv}\right).
\label{eq:area}
\end{equation}
At fixed Galactic energy, $pv=E_G(1+\gamma^{-1})$. As $v\to1$, $pv\to E_G$ and $b_{\max}^2\to R^2/(1-2M/R)$, so the interception area tends to a constant at low mass; it grows with the dipole moment and falls with $E_G$. Gravity takes over near $10^{14}$ GeV, where the gravitational energy at the surface, $Mm_M/R$, overtakes $gB_dR$. The same comparison of gravitational and magnetic energy decides whether a captured monopole can leave the star, as we discuss next.

Once a monopole stops inside the star, its contribution to the heating depends on where it settles. It sinks if its weight exceeds the opposing forces. In a normal core the stellar field exerts the force $gB$, which is larger than the weight of monopoles lighter than $\sim10^{14}$ GeV, so magnetic forces dominate their motion. The protons of an old NS core are expected to pair \cite{YakovlevPethick2004}. A Dirac monopole carries the flux $4\pi g=2\Phi_0$, which in a type-II core leaves it through two proton flux tubes \cite{Harvey1984}. If both tubes point radially outward, as we assume, their tension holds monopoles lighter than a few $\times10^{16}$ GeV at the crust-core interface, where the nucleon density, and so the catalysis rate, is several times lower than at the center. Our fiducial curve uses this superconducting model, and the band includes the other cases (SM Sec.~S2).

Whether a light monopole stays in the star is a separate question. A monopole at rest on the surface at the repulsive magnetic pole has the energy $E_\infty=m_Me^{\Phi_s}+gB_dR$, so it cannot escape if $m_M(1-e^{\Phi_s})>gB_dR$. Across our stellar models the threshold ranges over $\MRetNom$ GeV at the nominal spin-down field and over $\MRetFull$ GeV when the field ranges from half to twice its nominal value. This energy criterion does not give an escape probability: pre-existing flux tubes can carry a monopole through the core or return it to the crust \cite{Harvey1986}, so its residence time depends on the geometry of the interior field. Below this mass our heating bound assumes long-term retention.

To bound the heating power, we convert the ultraviolet flux limit \cite{Guillot2019} into a limit on the thermal luminosity of each star, assuming a blackbody spectrum and the most permissive distance and reddening of Ref.~\cite{Guillot2019}; this gives $L_\infty\lesssim10^{27}$ erg s$^{-1}$. At this luminosity neutrino losses are negligible and the star relaxes thermally in much less than its age, so the catalysis heat leaves as surface photons in steady state (SM Sec.~S3). The stars are built from the SFHo and DD2 relativistic mean-field EOSs \cite{Steiner2013,Typel2010}, their hyperonic versions \cite{Fortin2017}, computed with the library of Ref.~\cite{GuerriniEOS}, and three $\sigma\omega\rho$ models with different symmetry-energy slopes, for masses $1.2$--$2.0\,M_\odot$.

\begin{figure*}[t]
\includegraphics[width=\textwidth]{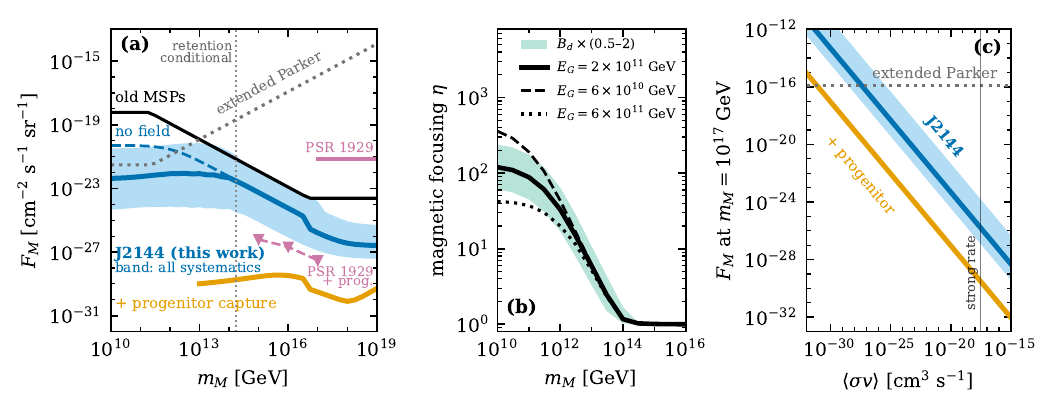}
\caption{(a) Upper bounds on the Galactic monopole flux for $\langle\sigma v\rangle=3\times10^{-18}$ cm$^3$ s$^{-1}$. The solid blue curve gives the median over stellar models at the fiducial inputs. The band spans the sampled combinations of stellar and monopole parameters. The dashed curve shows the fiducial result with the exterior dipole switched off. Below the dotted vertical line gravity alone does not bind a monopole at rest on the repulsive pole of the reference star, and the bound assumes retention. The orange curve includes progenitor capture, assuming that the monopoles survive collapse. Purple: PSR 1929+10 \cite{Freese1983}, without (solid) and with (dashed) progenitor capture \cite{FreeseKrasteva1998}. Black: old millisecond pulsars \cite{Mukhopadhyay2026}. Grey dotted: extended Parker bound for a seed field of $10^{-11}$ G \cite{Adams1993}. (b) Magnetic focusing factor for three Galactic kinetic energies and for half and twice the dipole field. (c) Bounds at $m_M=10^{17}$ GeV versus the catalysis rate; J2144 excludes the region above its lines.}
\label{fig:bounds}
\end{figure*}

\textit{Results}---At $m_M=10^{17}$ GeV, the ultraviolet luminosity limit and our fiducial model for capture by the neutron star alone give
\begin{align}
F_M<{}&\FidSeventeen\ {\rm cm^{-2}\,s^{-1}\,sr^{-1}}\nonumber\\
&\times\frac{L_{\infty,\max}}{1.2\times10^{27}\,{\rm erg/s}}\,\frac{333\,{\rm Myr}}{t}\,\frac{3\times10^{-18}\,{\rm cm^3/s}}{\langle\sigma v\rangle},
\label{eq:scaling}
\end{align}
for steady exposure and long-term retention [Fig.~\ref{fig:bounds}(a)]. This is two orders of magnitude below the bound from old millisecond pulsars \cite{Mukhopadhyay2026}; at this mass every member of our band lies below that bound.

At low mass the approach to the relativistic limit of Eq.~\eqref{eq:area} flattens the curve. At $10^{10}$ GeV the exterior field strengthens the bound by a factor of about 120 relative to the same model without it, because relativistic monopoles are hardly bent by gravity and would otherwise be captured only if aimed at the star. For a seed field of $10^{-11}$ G the fiducial bound lies below the extended Parker bound \cite{Adams1993} at all masses; the plateau of the latter and its break scale with the Galactic seed field, which is uncertain by many orders of magnitude \cite{Kobayashi2023}.

To understand the focusing, in Fig.~\ref{fig:bounds}(b) we show $\eta$. It is $\sim\EtaFid$ for relativistic monopoles and falls to one near $10^{14}$ GeV, where the gravitational energy at the surface, $Mm_M/R\simeq0.2\,m_M$, overtakes $gB_dR$.

Above $10^{14}$ GeV gravity focuses the monopoles, $b^2\simeq2MRm_M/pv$ grows with mass, and the bound falls until halo speeds replace the Galactic acceleration near $10^{18}$ GeV. The step near $3\times10^{16}$ GeV marks, in our aligned-tube model, the mass above which a monopole pulls free of the interface and settles deeper, where the nucleon density is higher. These regimes also order the systematics. For relativistic monopoles the interception enhancement scales as $B_d/E_G$, so $E_G$, the dipole field, the rest position and the exposure time dominate at low mass. At all masses the steady-capture bound scales as $1/t$, and at $10^{17}$ GeV the age and $E_G$ dominate. The EOS and the stellar mass change the bound by less than a factor of three for monopoles at the center, but by up to a factor of ten near $3\times10^{16}$ GeV, where the rest position is sensitive to the stellar mass. If the stellar field evolves, the light-monopole bound depends on the capture rate integrated over the true age of the star (SM Sec.~S3).

Super-Kamiokande bounds catalysis in the Sun for monopoles slower than $\beta_M=10^{-3}$ and a cross section $\propto1/\beta_{\rm rel}^2$ \cite{SuperK2012}. For $\beta_M=9\times10^{-4}$ and $10^{17}$ GeV, with the same law per target nucleon, monopoles at the center and our heating assumptions, J2144 gives a bound about $\SKgainBench$ times stronger; if only protons catalyze, the factor is $\SKgainBenchP$ (SM Eq.~(S26)).

Before the neutron star forms, its main-sequence progenitor can capture monopoles over a far larger area for $\sim10^7$ yr, and they sink to its center \cite{Frieman1988,FreeseKrasteva1998}. Their contribution today depends on how many reach the collapsing core and survive in the NS, which Ref.~\cite{Frieman1988} assumes. We compute this capture in an $n=3$ polytrope with electronic stopping calibrated to Ref.~\cite{Frieman1988} (SM Fig.~S2), with the progenitor moving through the halo at 230 km s$^{-1}$; the natal kick separates its motion from that of the present star. A slow progenitor weakens the bound by about ten percent at $10^{17}$ GeV and more strongly in the high-mass tail (SM Sec.~S3). If the monopoles survive, the progenitor supplies thousands of times more than the NS captures, and the bound drops to $\ProgSeventeen$ at $10^{17}$ GeV [orange in Fig.~\ref{fig:bounds}(a)]. We take the NS capture alone as our conservative bound.

The same luminosity limit constrains the catalysis rate if the incident monopole flux is specified. In ordinary matter an extra angular momentum of the monopole-nucleus system suppresses it for slow monopoles in heavy nuclei \cite{Arafune1983}; in the core the targets are free nucleons. Fermion-monopole scattering is still being clarified \cite{Csaki2026instanton,Craig2026}. In Fig.~\ref{fig:bounds}(c) we show the bound at $10^{17}$ GeV against $\langle\sigma v\rangle$. If the accumulated monopoles survive, a flux at the extended Parker bound requires a rate below $\sim\ReachFidFrac$ of a strong-interaction rate for fiducial inputs, and below $\sim\ReachConsFrac$ for the weakest model in the band. At that flux the star would hold $\sim10^{19}$ monopoles, and whether annihilation depletes them depends on the interior field, which the spin-down does not measure (SM Sec.~S3). As an upper reference, unit absorption in a single nucleon s wave, motivated by the vacuum fermion-monopole channel \cite{Csaki2026instanton}, would exceed our normalization by two orders of magnitude (SM Sec.~S3); the in-medium rate has not been computed. For monopoles that destroy three baryons per event \cite{Craig2026}, our heating formula applies with three times the event rate if the charge, capture, residence and deposited fraction are unchanged.

\textit{Conclusions}---At $10^{17}$ GeV the ultraviolet limit of J2144 bounds the flux of catalyzing monopoles to $F_M\lesssim\FidSeventeen$ cm$^{-2}$ s$^{-1}$ sr$^{-1}$ for fiducial inputs, our reference rate and a surviving population; the weakest model in our band gives a bound two orders of magnitude weaker. At this mass, if the accumulated monopoles survive, a flux at the extended Parker bound requires catalysis to be suppressed by eight to ten orders of magnitude. Kolb and Turner identified magnetic deflection as an uncertainty in the capture \cite{KolbTurner1984}. For our reference star the dipole raises the angle-averaged rate at which light monopoles strike the surface by about 120 at $10^{10}$ GeV. Individual monopoles can still be deflected away, and turning this enhancement into a heating bound requires long-term retention. Within the dipole model a larger $gB_dR/pv$ gives stronger focusing, but each star needs its own dipole moment, compactness and exposure history. For a fixed exposure and catalysis rate, a deeper thermal luminosity limit tightens the flux bound in direct proportion. Infrared forecasts for J2144 give improvements of the luminosity limit by factors of 7 to 180 \cite{Raj2024JWST}. Interpreting such a limit requires the in-medium catalysis rate and the surviving monopole population. For light monopoles, that population depends on the geometry of the interior field.

\begin{acknowledgments}
We thank M. Guerrini for the public EOS library used for the SFHo and DD2 stars. The AI assistants Claude Code by Anthropic and Codex by OpenAI helped write and check the codes and the text. The author takes full responsibility for the content.
\end{acknowledgments}

\bibliography{refs_monopole}

\end{document}


\title{Supplemental Material: The coldest neutron star bounds the flux of grand-unified magnetic monopoles}
\author{Bharat Kumar}
\affiliation{Department of Physics and Astronomy, National Institute of Technology, Rourkela 769008, India}
\date{\today}
\maketitle

\section{Introduction}
\label{sec:intro}

The far-ultraviolet flux limit on PSR J2144$-$3933 constrains the heat that captured monopoles can supply. Converting that limit to an incident monopole flux requires both the energy released per retained monopole and the number accumulated over the star's lifetime. Section~\ref{sec:model} derives these quantities from the stellar structure, the observed flux and the monopole trajectories. Section~\ref{sec:results} gives the flux bounds, their dependence on the model inputs and the separate contribution from progenitor capture. Section~\ref{sec:conclusions} translates the bounds into limits on the catalysis rate. We use $G=c=\hbar=k_B=1$ in formulas unless units are written explicitly.

\section{Model}
\label{sec:model}

For the stellar core we tabulate cold ($T=0.1$ MeV), neutrinoless, $\beta$-equilibrated matter on 160 baryon densities $n_B=0.08$--$1.5$ fm$^{-3}$. SFHo \cite{Steiner2013} (nucleons, electrons) and SFHoY \cite{Fortin2017} (with hyperons) are computed with the SFHo engine of Ref.~\cite{GuerriniEOS}, and DD2 \cite{Typel2010} and DD2Y (the hyperonic DD2 model compared in Ref.~\cite{Fortin2017}; electrons and muons) with its density-dependent engine. Three $\sigma\omega\rho$ models with $\sigma^3$, $\sigma^4$ and $\omega^2\rho^2$ terms are fitted to $n_0=0.16$ fm$^{-3}$, $E/A=-16$ MeV, $K=240$ MeV, $m^*/m=0.65$, $J=32$ MeV and $L=40$, 60 and 90 MeV. Each table stores $n_B$, the energy density $\varepsilon$, the pressure $P$, the neutron, proton and hyperon densities, the Dirac effective mass and the nucleon Fermi velocities $v_{F,i}=k_{F,i}/(k_{F,i}^2+m_i^{*2})^{1/2}$.

Below $n_t=0.08$ fm$^{-3}$ we use the four-piece SLy fit of Read \textit{et al.} \cite{Read2009}, $P=K_i\rho^{\Gamma_i}c^2$ with continuity of $\varepsilon$ at the dividing densities. The core and crust tables are merged at $n_t$, points with non-increasing $P$ are removed, and $\varepsilon$ is rebuilt from the first law,
\begin{equation}
\frac{\varepsilon_{i}}{n_{i}}=\frac{\varepsilon_{i-1}}{n_{i-1}}+\frac12\left(\frac{P_i}{n_i^2}+\frac{P_{i-1}}{n_{i-1}^2}\right)(n_i-n_{i-1}),
\label{eq:firstlaw}
\end{equation}
so that $\mu_B=(\varepsilon+P)/n_B$ is consistent along the whole star. We test this consistency below using the Tolman-Klein condition.

We integrate the Tolman-Oppenheimer-Volkoff equations in $\ln P$ from the center to the surface,
\begin{align}
\frac{dr}{d\ln P}&=-\frac{P\,r(r-2m)}{(\varepsilon+P)(m+4\pi r^3P)},\label{eq:tov1}\\
\frac{dm}{d\ln P}&=4\pi r^2\varepsilon\,\frac{dr}{d\ln P},\qquad \frac{d\Phi}{d\ln P}=-\frac{P}{\varepsilon+P},\\
\frac{dN_B}{d\ln P}&=\frac{4\pi r^2n_B}{\sqrt{1-2m/r}}\frac{dr}{d\ln P},
\end{align}
and shift $\Phi$ so that $e^{2\Phi(R)}=1-2M/R$. Sequences use central pressures $5$--$2000$ MeV fm$^{-3}$ and stop at the maximum mass, at the end of the table or where $c_s^2=dP/d\varepsilon$ exceeds one. A star of given mass is found by root-finding in $\ln P_c$. Table~\ref{tab:eos} lists the 1.4 $M_\odot$ stars; SFHo and DD2 reproduce their published maximum masses and radii.

\begin{table*}
\caption{Stars at $M=1.4\,M_\odot$ and the resulting bounds (conservative J2144 inputs, monopoles at the center, $\langle\sigma v\rangle=3\times10^{-18}$ cm$^3$ s$^{-1}$, $f=1$). $e^{\Phi_c}$ is the central lapse; $L_{\infty,\max}$ is the J2144 limit for that star.}
\label{tab:eos}
\begin{ruledtabular}
\begin{tabular}{lccccccc}
EOS & $M_{\max}$ [$M_\odot$] & $R$ [km] & $n_c$ [fm$^{-3}$] & $e^{\Phi_c}$ & $L_{\infty,\max}$ [$10^{27}$ erg s$^{-1}$] & $F_M(10^{10}\,{\rm GeV})$ & $F_M(10^{17}\,{\rm GeV})$\\
\hline
DD2 & 2.41 & 13.24 & 0.353 & 0.683 & 1.21 & $1.28\times10^{-21}$ & $1.65\times10^{-26}$ \\
DD2Y & 2.03 & 13.24 & 0.361 & 0.682 & 1.21 & $1.30\times10^{-21}$ & $1.67\times10^{-26}$ \\
RMF\_L40 & 2.45 & 12.69 & 0.374 & 0.674 & 1.22 & $1.33\times10^{-21}$ & $1.64\times10^{-26}$ \\
RMF\_L60 & 2.44 & 12.96 & 0.374 & 0.675 & 1.21 & $1.28\times10^{-21}$ & $1.61\times10^{-26}$ \\
RMF\_L90 & 2.43 & 13.50 & 0.359 & 0.683 & 1.21 & $1.22\times10^{-21}$ & $1.59\times10^{-26}$ \\
SFHo & 2.05 & 11.96 & 0.511 & 0.639 & 1.23 & $1.16\times10^{-21}$ & $1.34\times10^{-26}$ \\
SFHoY & 1.99 & 11.96 & 0.511 & 0.639 & 1.23 & $1.16\times10^{-21}$ & $1.34\times10^{-26}$ \\

\end{tabular}
\end{ruledtabular}
\end{table*}

Consider a cold star in which a monopole destroys one baryon at radius $r$. The decay products ($e^+\pi^0$ from protons, $e^+\pi^-$ from neutrons) have energies of hundreds of MeV and stop within the core: the $\pi^0$ decays to photons, the charged pion is absorbed on nucleon pairs on a strong-interaction time scale, much shorter than its decay time of $2.6\times10^{-8}$ s, and the positron annihilates on the degenerate electrons. The local energy released is therefore the change of the total energy at fixed entropy (zero) when one baryon is removed and charge neutrality and $\beta$ equilibrium are restored, which is the baryon chemical potential $\mu_B=(\varepsilon+P)/n_B$ at $T=0$. A photon or heat quantum produced at $r$ is redshifted by $e^{\Phi(r)}$ on its way out, so a distant observer receives $e^{\Phi(r)}\mu_B(r)$.

Hydrostatic equilibrium, $dP/dr=-(\varepsilon+P)d\Phi/dr$, together with the Gibbs-Duhem relation at $T=0$, $dP=n_Bd\mu_B$, gives $d\ln\mu_B/dr=-d\Phi/dr$, that is,
\begin{equation}
e^{\Phi(r)}\mu_B(r)=e^{\Phi(R)}\mu_B(R)=\mu_s\sqrt{1-2M/R}\equiv\mu_\infty ,
\label{eq:tk}
\end{equation}
the Tolman-Klein condition for a cold, catalyzed star \cite{Tolman1930,Klein1949}, with $\mu_s=930.4$ MeV for $^{56}$Fe at zero pressure. The energy delivered to infinity per catalysis is therefore independent of where the monopoles sit. We use Eq.~\eqref{eq:tk} as a check of the EOS tables and the integration: $e^{\Phi}\mu_B$ is constant to $\TKspread$ through the core of every star, and its value differs from $\mu_s\sqrt{1-2M/R}$ by $\TKoffset$\% because the crust fit does not end exactly at $\mu_s$. At 1.4 $M_\odot$, $\mu_\infty=\MuInfRange$ MeV.

To obtain the luminosity limit for J2144, we use its HST F125LP image, which gives a 3$\sigma$ upper bound $f_\nu<5.9$ nJy at the pivot wavelength 1438 \AA\ \cite{Guillot2019}. Following Ref.~\cite{Guillot2019},
\begin{equation}
f_\nu=\left(\frac{R_\infty}{d}\right)^2\pi B_\nu(T_\infty)\,10^{-0.4A_\nu},
\label{eq:fnu}
\end{equation}
where $R_\infty=R/\sqrt{1-2M/R}$ and $B_\nu$ is the Planck function. For $A_\nu$ we use the far-ultraviolet branch of the Cardelli-Clayton-Mathis law \cite{Cardelli1989} with $R_V=3.1$: with $x=1/\lambda$ in $\mu$m$^{-1}$,
\begin{align}
\frac{A_\lambda}{A_V}&=a(x)+\frac{b(x)}{R_V},\\
a&=1.752-0.316x-\frac{0.104}{(x-4.67)^2+0.341}+F_a,\\
b&=-3.090+1.825x+\frac{1.206}{(x-4.62)^2+0.263}+F_b,
\end{align}
$F_a=-0.04473(x-5.9)^2-0.009779(x-5.9)^3$ and $F_b=0.2130(x-5.9)^2+0.1207(x-5.9)^3$, which gives $A_{1438}/A_V=2.76$. We solve Eq.~\eqref{eq:fnu} for $T_\infty$ and set $L_{\infty,\max}=4\pi R_\infty^2\sigma_{\rm SB}T_\infty^4$. As a check, $R=10$ km, $M=1.4\,M_\odot$, $d=192$ pc and $E(B-V)=0.06$ give a surface temperature $T_\infty(1-2M/R)^{-1/2}=\TsGuillotCheck$ K, the $4.2\times10^4$ K of Ref.~\cite{Guillot2019}. Our conservative choice is $d=192$ pc and $E(B-V)=0.06$, the upper end of the 1$\sigma$ distance interval and of the reddening range $0$--$0.06$ adopted in Ref.~\cite{Guillot2019}, which gives $L_{\infty,\max}=\LmaxCons$ erg s$^{-1}$ and surface temperatures $\TsCons\times10^4$ K for our stars. The fiducial choice $d=172$ pc and $E(B-V)=0.03$ gives $\LmaxFid$ erg s$^{-1}$, a bound stronger by a factor 1.6. A non-thermal contribution to the ultraviolet flux would only lower the thermal limit.

PSR J0108$-$1431 has a characteristic age of 196 Myr. Its far-ultraviolet image shows a putative counterpart with $9.0\pm3.2$ nJy at 1528 \AA, and the 3$\sigma$ upper bound is 14 nJy \cite{Abramkin2021}; we use the upper bound. With $d=300$ pc, the upper end of its parallax distance, and $E(B-V)=0.03$, the same calculation gives $L_{\infty,\max}=(1.0$--$1.2)\times10^{28}$ erg s$^{-1}$ and, at fixed capture and residence, bounds $\JzeroOneFac$ times weaker than J2144 at every mass. It provides a cross-check that does not depend on the distance and age of J2144.

Let $F_M$ be the monopole intensity (number per cm$^2$ per s per sr), isotropic far from the star. From each direction, monopoles with impact parameter $b<b_{\max}$ reach the surface, so the rate of surface interception is
\begin{equation}
\dot N_M=\int d\Omega\,F_M\,\pi b_{\max}^2=4\pi^2b_{\max}^2F_M .
\label{eq:capture}
\end{equation}
Without gravity $b_{\max}=R$ and Eq.~\eqref{eq:capture} reduces to the flux through a sphere, $\pi F_M\times4\pi R^2$. This is the normalization of Freese and Krasteva, $N_M=F_M\,4\pi R^2[1+2M/(Rv^2)]\,\tau\,(\pi\,{\rm sr})$ \cite{FreeseKrasteva1998}. Reference~\cite{Mukhopadhyay2026} uses $N_M=(2\pi/3)\pi R_{\rm cap}^2F_M\tau$, which is smaller by $4\pi/(2\pi/3)=6$.

For a particle of unit mass with speed $v$ at infinity, $E=\gamma$ and the angular momentum is $\ell=\gamma vb$. In the Schwarzschild exterior the radial equation is $\dot r^2=E^2-(1-2M/r)(1+\ell^2/r^2)$, and the particle reaches $r=R$ if $\dot r^2(R)\ge0$ and no turning point lies outside $R$. For $R$ outside the peak of the effective potential this gives
\begin{equation}
b_{\max}^2=\frac{R^2}{\gamma^2v^2}\left[\frac{\gamma^2}{1-2M/R}-1\right],
\label{eq:bmax}
\end{equation}
which reduces to $R^2(1+2M/Rv^2)$ for $v\ll1$ and $M\ll R$. The peak of the effective potential for the critical orbit, the unstable circular orbit, lies at
\begin{equation}
r_c=2M\,\frac{3+\sqrt{1+8v^2}}{1+\sqrt{1+8v^2}},
\end{equation}
which runs from $4M$ for $v\to0$ to $3M$ for $v\to1$. For our most compact stars $r_c>R$ for slow monopoles; the particle must then clear the barrier, and we evaluate Eq.~\eqref{eq:bmax} at $r_{\rm eff}=\max(R,r_c)$. Of the monopoles that reach the surface, only the fraction $f_s$ that stops on its first chord through the star is counted (Eq.~\eqref{eq:stoppedfraction}), so $b_{\max}^2\to f_sb_{\max}^2$ in Eq.~\eqref{eq:capture}.

Galactic magnetic fields give a monopole of Dirac charge a kinetic energy $E_G\sim2\times10^{11}$ GeV \cite{Turner1982,Kobayashi2023,Mukhopadhyay2026}. With $\gamma_G=1+E_G/m_M$, $v_G=(1-\gamma_G^{-2})^{1/2}$, and $v=\max(v_G,v_{\rm vir})$ with $v_{\rm vir}=10^{-3}$, as in Ref.~\cite{Mukhopadhyay2026}. Monopoles with $m_M\lesssim10^{11}$ GeV are relativistic, and $v=v_{\rm vir}$ for $m_M\gtrsim4\times10^{17}$ GeV.

A monopole slower than the electron Fermi velocity loses energy to the degenerate electrons at the rate \cite{Ahlen1982,FreeseKrasteva1998}
\begin{equation}
\frac{dE}{dx}=\frac{2\pi n_e(eg)^2\beta}{c\,p_F}\Lambda ,
\end{equation}
where we have replaced $m_ev_F$ by the relativistic Fermi momentum $p_F$ and $\Lambda$ is a Coulomb logarithm of order one. With the Dirac charge $eg=\hbar c/2$ and $n_e=p_F^3/3\pi^2\hbar^3$,
\begin{equation}
\frac{dE}{dx}=\frac{\beta\,(p_Fc)^2}{6\pi\hbar c}\Lambda=2.7\,\beta\Lambda\left(\frac{p_Fc}{100\,{\rm MeV}}\right)^2{\rm MeV\,fm^{-1}} .
\end{equation}
We take $\Lambda=1$, the electron fraction $Y_e=0.06$ in the core and 0.4 in the crust. A monopole that falls from rest at infinity has the local speed $\beta^2=1-e^{2\Phi(r)}$, and a local energy loss $dE$ at $r$ lowers its energy at infinity by $e^{\Phi(r)}dE$; we integrate $e^{\Phi}dE/dx$ along straight coordinate chords. Along a diameter the loss is $(0.75$--$1.0)\times10^{17}$ GeV for all stars; the proper length along a radial ray is longer than the coordinate length, so this underestimates the loss for the same drag. The kinetic energy relative to the star, $(\gamma_w-1)m_M$ with the relative Lorentz factor $\gamma_w$ defined below, is below $5\times10^{13}$ GeV for every mass and speed in our velocity model, attained by heavy monopoles in the fast tail of the halo distribution, and is $\lesssim10^{12}$ GeV for relativistic ones. The margin along a diameter is therefore larger than $10^3$.

Grazing monopoles cross less matter. For a chord of impact parameter $p$ at the surface, we tabulate the loss and find the critical $p_{\rm crit}$ at which it equals the kinetic energy at infinity. For isotropic incident intensity, the flux through a surface element carries a factor $\cos\theta$, where $\theta$ is the angle to the inward normal. Thus $p^2/R^2=\sin^2\theta$ is uniform among surface crossings. In the straight-chord model the fraction that stop on the first passage is
\begin{equation}
f_s=\left(\frac{p_{\rm crit}}{R}\right)^2 .
\label{eq:stoppedfraction}
\end{equation}
We find $f_s>0.99$ for relativistic monopoles and $f_s>0.95$ across the sampled grid. We count only stopping on the first passage, since a monopole that leaves with energy above its rest energy need not return, and we do not count stopping by nucleons. A monopole that cannot enter a superconducting core still crosses the normal crust, which on one inward radial crossing removes $(0.7$--$2.3)\times10^{15}$ GeV, again larger than the kinetic energy at infinity. These estimates extrapolate the drag law of slow monopoles and assume isotropic incidence at the surface; the margin along deep chords makes capture robust there, and it vanishes continuously toward grazing chords.

The catalysis rate per monopole is $e^{\Phi(r_M)}n_N(r_M)\langle\sigma v\rangle$, with $n_N$ the nucleon density, so the bound depends on where the monopole comes to rest. A monopole at rest feels its weight $m_Ma(r)$ toward the center, with the proper acceleration of a static observer
\begin{equation}
a(r)=\frac{m(r)+4\pi r^3P(r)}{r^2\sqrt{1-2m(r)/r}},
\end{equation}
which vanishes at the center and peaks at $a_{\max}\simeq(1.4$--$4.7)\times10^{14}$ cm s$^{-2}$ in the outer core of our stars, and a force $F$ that pushes it outward.

In a normal core the interior field exerts $F=gB$, which we take equal to $gB_d=4.3\times10^4$ dyn for the spin-down field of Eq.~\eqref{eq:dipole}. If $m_Ma_{\max}>F$, which with $B_d$ evaluated for each star holds for $m_M\gtrsim\MCross$ GeV, the monopole rests on the magnetic axis where $m_Ma(r)=F$, close to the center. For lighter monopoles magnetic forces dominate the interior motion. In this model they drift along the field lines at the terminal speed at which the electronic stopping balances $gB$, $v_t=6\pi gB/p_F^2$ (with $\Lambda=1$), which is $\sim10^{-3}$. For a uniform interior field the lines are vertical chords, and the time-averaged rate is the flux-weighted average over chords of $e^\Phi n_N$ with weight $1/v_t\propto p_F^2$. This time average assumes ongoing residence; the fraction of monopoles that escape and the time they spend outside are not known (see the escape criterion below). The energy the drifting monopoles draw from the field, $\sim gBv_t\sim10^{12}$ erg s$^{-1}$ each, is negligible against the catalysis power, $\sim10^{18}$ erg s$^{-1}$ each. If instead the field is confined to the crust, light monopoles circulate in the crust, and we use the crust average with the same weight.

Pairing of the core protons makes the core a superconductor \cite{YakovlevPethick2004}. The flux $4\pi g=hc/e=2\Phi_0$ of a Dirac monopole, with $\Phi_0=hc/2e$, must then leave through two singly quantized proton flux tubes \cite{Harvey1984}, which we model in a type-II core. Each has the London line tension
\begin{equation}
T_1=\left(\frac{\Phi_0}{4\pi\lambda}\right)^2\ln\frac{\lambda}{\xi},
\end{equation}
which is $1.7\times10^7$, $6.2\times10^6$ and $2.0\times10^6$ dyn for $\lambda=50$, 100 and 200 fm and $\xi=10$ fm. For tube tangents $\hat{\bm t}_1$ and $\hat{\bm t}_2$ directed away from the monopole, the radial force is $T_1(\hat{\bm t}_1+\hat{\bm t}_2)\cdot\hat{\bm r}$. Our fiducial model takes both tangents radially outward, so $F=2T_1$; other topologies, for example a tube that ends on a monopole of opposite charge \cite{Harvey1986}, give a smaller or inward force. If $m_Ma_{\max}>2T_1$, which for $\lambda=100$ fm requires $m_M\gtrsim(1.5$--$5)\times10^{16}$ GeV, the monopole rests where $m_Ma(r)=2T_1$; otherwise it rests at the crust-core interface, $n_B=0.08$ fm$^{-3}$.

For light monopoles, the rate relative to the center is lower by $\FacN$ for the drift, $\FacCrust$ for the crust-confined field and $\FacSC$ at the interface, over our 34 stars. For heavy monopoles all cases give the center to within a few percent. The fiducial curve uses the superconducting core with $\lambda=100$ fm; the envelope in Sec.~\ref{sec:results} includes $\lambda=50$ and 200 fm, the normal core with $B_{\rm in}=B_d\times(0.5$--$2)$, the crust-confined field and the baryon-weighted distribution. The binding of a monopole to the flux tubes of the stellar field, and the strength of the proton pairing at the highest densities, are not modeled; both would move the rest position between the cases above, and other flux topologies could give residence histories outside our examples.

The cases above assume that the monopole stays in the star. A monopole at rest on the surface at the repulsive magnetic pole has, in the static exterior potential, the energy at infinity $E_\infty=m_Me^{\Phi(R)}+gB_dR$. Escape through the static conservative force is therefore forbidden if $E_\infty<m_M$, that is if
\begin{equation}
\label{eq:retain}m_M\left(1-e^{\Phi(R)}\right)>gB_dR .
\end{equation}
At the spin-down field this holds for $m_M>\MRetNom$ GeV over our stars ($1.7\times10^{14}$ GeV for the reference star, the line in Fig.~2 of the Letter); including $B_d\times(0.5$--$2)$ the threshold ranges over $\MRetFull$ GeV. Below the threshold an energetically open channel does not determine an escape probability. A lighter monopole in a normal core drifts along the interior field lines and can reach the repulsive pole. In a superconducting core it is attached to flux tubes; Harvey, Ruderman and Shaham show that pre-existing tubes of the stellar field can attach to a monopole, carry it through the core and return it to the crust \cite{Harvey1986}, so its residence time depends on the geometry of the interior field. Electronic drag dissipates energy while the monopole moves, but a permanent binding site needs a restoring force or pinning. Our bounds below the threshold therefore assume long-term retention.

Heavy monopoles move with halo speeds; monopoles with the Dirac charge can stay clustered in the Galaxy only for $m_M\gtrsim10^{18}$ GeV \cite{Kobayashi2023}. We describe the halo speeds $u_h$ in the non-rotating halo frame by a Maxwellian with dispersion parameter $v_0=220$ km s$^{-1}$, truncated at 544 km s$^{-1}$. Galactic magnetic fields add a kinetic energy $E_G$ \cite{Turner1982,Kobayashi2023}, which we combine with the halo speed through $\gamma=1+E_G/m_M+u_h^2/2$; this interpolates between the halo-bound and the field-accelerated regimes. We take $E_G=6\times10^{10}$, $2\times10^{11}$ and $6\times10^{11}$ GeV. J2144 moves through the halo with the Galactic rotation and its transverse velocity of 135 km s$^{-1}$, from the VLBI proper motion and the distance of 172 pc in Ref.~\cite{Guillot2019}; the direction of the latter relative to the rotation is unknown, and we take stellar speeds $v_\star=100$, 230 and 370 km s$^{-1}$. With $\mu=\hat{\bm u}\cdot\hat{\bm v}_\star$, the relative Lorentz factor and speed follow from relativistic velocity composition, $\gamma_w=\gamma_u\gamma_\star(1-uv_\star\mu)$ and $w=(1-\gamma_w^{-2})^{1/2}$. For the intensity defined in the halo frame, $F_M=n\langle u\rangle/4\pi$, the density of each stream in the stellar frame is $n\gamma_w/\gamma_u$, and the capture rate per unit asymptotic time is
\begin{equation}
\dot N_M=4\pi^2\,\frac{\langle(\gamma_w/\gamma_u)\,w\,b_{\max}^2(w)\rangle}{\langle u\rangle}\,F_M ,
\label{eq:capvel}
\end{equation}
which reduces to Eq.~\eqref{eq:capture} for a single speed and $v_\star=0$. We evaluate the averages with $6\times10^4$ Monte Carlo samples of $u_h$ and of the angle between $\bm u$ and $\bm v_\star$. The velocity average can raise or lower the capture relative to a single speed of $10^{-3}$, depending on the mass and on $v_\star$. For our 1.4 $M_\odot$ SFHo star the ratio is 1.63, 1.31 and 0.93 at $10^{19}$ GeV, and 0.95, 0.93 and 0.74 at $10^{18}$ GeV, for $v_\star=100$, 230 and 370 km s$^{-1}$.

Outside the star the static dipole field is $\bm B=-\nabla\psi$ with $\psi=\mu\cos\theta/r^2$ and $\mu=B_dR^3$, where $B_d$ is the equatorial surface field. A magnetic charge $g$ feels $\bm F=g\bm B$ and moves in the conservative potential $U=g\psi$. We take the dipole moment from the vacuum spin-down of an orthogonal rotator,
\begin{equation}
\label{eq:dipole}\mu=3.2\times10^{19}\,{\rm G}\,(10\,{\rm km})^3\left(\frac{I}{10^{45}\,{\rm g\,cm^2}}\right)^{1/2}\left(\frac{P\dot P}{\rm s}\right)^{1/2},
\end{equation}
with $P=8.51$ s and the intrinsic $\dot P=4.05\times10^{-16}$ after the Shklovskii correction \cite{Guillot2019}, and the moment of inertia $I$ of each star from the fit of Lattimer and Schutz \cite{LattimerSchutz2005}, which gives $I=(1.2$--$2.8)\times10^{45}$ g cm$^2$ over our stars. For the reference star ($M=1.4\,M_\odot$, $R=11.96$ km, $I=1.42\times10^{45}$ g cm$^2$), $\mu=\Mudip$ G cm$^3$ and $B_d=\Bdip$ G. For the Dirac charge $g=e/2\alpha=3.29\times10^{-8}$ statC the scale of the potential is
\begin{equation}
K\equiv gB_dR=\frac{g\mu}{R^2}=\Kmag\ {\rm GeV}.
\end{equation}
$U$ is attractive over one magnetic hemisphere and repulsive over the other, and a charge of the opposite sign sees the mirror image. In a corotation estimate the electric field is $E/B\sim\Omega r/c$, which is $3\times10^{-5}$ at the surface and $3\times10^{-4}$ at $10R$; we neglect the resulting transverse force on a moving monopole. Corotation fixes the net Goldreich-Julian charge density, of order $10^{10}e$ cm$^{-3}$ here \cite{Goldreich1969}; the total lepton density also depends on the pair multiplicity, and we neglect magnetospheric stopping.

In units of $R$ and $R/c$, with $\bm u=\bm p/m_M$ and $\epsilon=(1+u^2)^{1/2}$,
\begin{equation}
\frac{d\bm x}{dt}=\frac{\bm u}{\epsilon},\qquad
\frac{d\bm u}{dt}=\frac{K}{m_M}\,\frac{3(\hat{\bm z}\cdot\hat{\bm r})\hat{\bm r}-\hat{\bm z}}{\rho^3}-\frac{M}{R}\,\frac{\epsilon\,\hat{\bm r}}{\rho^2},
\label{eq:eom}
\end{equation}
where $\rho=r/R$ and the dipole points along $\hat{\bm z}$. In this field-free trajectory model $\epsilon\,e^{-(M/R)/\rho}$ is conserved. We use this model of gravity only to compute a ratio of areas, as explained below.

We launch monopoles from a plane at $\rho_0=3000$, correct the initial momentum and area for the central gravitational field, and neglect the magnetic impulse before launch. We sample isotropic incident directions and offsets uniform in area on the launch plane. With $z=p_\infty v/m_M=\gamma_\infty v^2$, $C=M/R$ and $q$ the relative quadrupole strength ($q=0$ for the dipole), the sampling radius in units of $R$ is $b_{\rm trial}=1.3\max\{[1+2|K|(1+2|q|)/(m_Mz)]^{1/2},[1+2C\gamma_\infty/z]^{1/2}\}+0.5$. The launch speed follows from energy conservation, and the launch offset is mapped to the impact parameter at infinity by angular-momentum conservation. We integrate Eq.~\eqref{eq:eom} with a fourth-order Runge-Kutta scheme whose step is limited to 1\% of $\rho/v$ and of $u/|d\bm u/dt|$ near the star, and record a surface interception at $\rho=1$; the stopped fraction in Eq.~\eqref{eq:stoppedfraction} is applied separately in the flux calculation. For a launch momentum $p_0$, the inferred area at infinity is $\sigma_\infty=\pi R^2b_{\rm trial}^2(p_0/p_\infty)^2N_{\rm hit}/N$, with $N=4000$ for each point on the fiducial curve; the factor $(p_0/p_\infty)^2$ cancels in $\eta$. Because the dipole is fixed and the directions are isotropic, one sign of $g$ suffices. All random numbers for a point are drawn in advance from a seeded generator, so the results do not depend on the number of threads. The focusing factor is
\begin{equation}
\eta=\frac{\sigma(K)}{\sigma(K=0)}
\end{equation}
at the same gravity, and multiplies the exact Schwarzschild result in Eq.~\eqref{eq:capvel}.

We checked the trajectory integration in three ways. (i) Without the field, Eq.~\eqref{eq:eom} has the exact capture radius $b^2=R^2(\epsilon_\infty^2e^{2M/R}-1)/(\epsilon_\infty^2-1)$, which our integration reproduces: $\FFmc\pm\FFerr$ versus $\FFex$ at $v=0.06$. (ii) Increasing $b_{\rm trial}$ by a factor 1.7 changes $\sigma$ by less than its statistical error. (iii) Reducing the step size by a factor 2.5 changes $\sigma$ by 1\%.

The surface field of a pulsar need not be a centered dipole. We add to the dipole an axisymmetric quadrupole, $\psi_q=\kappa(3\cos^2\theta-1)/2r^3$, with a polar surface field $q$ times the dipolar one, or displace the dipole by $\delta$ along its axis, and average over both signs of $g$, since the two signs no longer see mirror-image fields. Table~\ref{tab:geom} gives $\eta$ with its statistical error. The largest change is $\GeomDev$\%, for $q=3$ at $10^{13}$ GeV, a paired difference of about two standard errors; all other changes are within the errors. This is consistent with capture of relativistic monopoles from impact parameters $\sim(K/pv)^{1/2}R\sim10R$, where the quadrupole, which falls faster by one power of $r$, and the offset matter little. These tests cover the alignments, strengths and offsets listed.

\begin{table}[h]
\caption{Focusing factor $\eta$ with its Monte Carlo error, for fiducial $E_G$ and $B_d$, for a centered dipole and for other field geometries (both signs of $g$ averaged for the latter).}
\label{tab:geom}
\begin{ruledtabular}
\begin{tabular}{lcccc}
$m_M$ [GeV] & $10^{10}$ & $10^{11}$ & $10^{12}$ & $10^{13}$\\
\hline
dipole & $122\pm2$ & $90\pm1$ & $33\pm1$ & $5.8\pm0.1$\\
quadrupole, $q=0.5$ & $122\pm2$ & $90\pm2$ & $33\pm1$ & $5.7\pm0.1$\\
quadrupole, $q=1$ & $124\pm3$ & $92\pm2$ & $34\pm1$ & $5.9\pm0.2$\\
quadrupole, $q=3$ & $130\pm5$ & $96\pm3$ & $35\pm1$ & $6.3\pm0.3$\\
dipole offset 0.3R & $122\pm2$ & $90\pm1$ & $33\pm1$ & $5.8\pm0.1$\\
dipole offset 0.5R & $122\pm2$ & $90\pm1$ & $33\pm1$ & $5.8\pm0.1$\\
\end{tabular}
\end{ruledtabular}
\end{table}

$\eta$ depends on $K$ through $K/pv$. A fit through the origin to all simulated points with $v\ge0.95$ on the three $E_G$ curves gives $\eta-1\simeq\EtaCoef\,K/pv$, with pointwise coefficients 0.76--0.78. This is the analog of gravitational focusing, $1+2Mm_M/Rpv$, with $K$ in place of $2Mm_M/R$. The scale follows from the transverse impulse $\sim g\mu/(vb^2)$, which bends a monopole strongly for $b^2\lesssim g\mu/pv$; the coefficient is empirical and applies to relativistic monopoles at the reference compactness. Monopoles arriving from either side of the equator can reach the attractive hemisphere (Fig.~1 of the Letter). For slower monopoles $\eta-1$ falls below this because gravity already focuses them. For the fiducial $E_G$, $\eta=\EtaFid$ at $10^{10}$ GeV and $\EtaHund$ at $10^{11}$ GeV, and $\eta\to1$ at $m_M\gtrsim3\times10^{14}$ GeV, where $Mm_M/R>K$. Varying $E_G$ over $6\times10^{10}$--$6\times10^{11}$ GeV or $B_d$ over a factor $0.5$--$2$ one at a time gives $\eta=\EtaRange$ at $10^{10}$ GeV. When both differ from fiducial we scale $\eta-1$ by the product of the two separate ratios; direct integration at the two extreme corners for the reference star gives $\EtaCornerLo$ and $\EtaCornerHi$, within 2\% of this rule. For other stars we scale $\eta-1$ with $K\propto\mu/R^2\propto I^{1/2}/R^2$ at fixed $P\dot P$.

\section{Results}
\label{sec:results}

The bound of Eq.~\eqref{eq:bound}, with Eq.~\eqref{eq:capvel} and $\eta$, is evaluated for every combination of: seven EOSs and masses $M=1.2$, 1.4, 1.6, 1.8, 2.0 $M_\odot$ below each maximum mass (34 stars); six residence cases (superconducting core with $\lambda=50$, 100, 200 fm, normal core, crust-confined field, baryon-weighted distribution, as described in Sec.~\ref{sec:model}); ages $t=111$, 333 and 1000 Myr; $E_G=6\times10^{10}$, $2\times10^{11}$, $6\times10^{11}$ GeV; $v_\star=100$, 230, 370 km s$^{-1}$; $B_d\times0.5$, 1, 2 about the spin-down value; and $f=1$, $1/2$. All use the conservative luminosity limit ($d=192$ pc, $E(B-V)=0.06$). This gives \NEnv\ curves. The fiducial curve is the median over the 34 stars of the curves with the superconducting core ($\lambda=100$ fm), $t=333$ Myr, $f=1$, $E_G=2\times10^{11}$ GeV, $v_\star=230$ km s$^{-1}$ and the spin-down $B_d$.

At each monopole mass, the lower and upper edges of the band are the smallest and largest flux limits among the $\NEnv$ sampled combinations. The upper edge therefore gives the weakest bound at that mass. For monopoles at the center the stellar models change the bound by less than a factor $\EosSpread$; with the fiducial superconducting residence the spread reaches $\EosSpreadFid$ at $\EosSpreadFidMass$ GeV, where the rest position is sensitive to the stellar mass. At $10^{10}$ GeV the age alone changes the bound by a factor $\SensAgeTen$. Varying $E_G$ alone changes the bound by a similar factor.

For a time-dependent field or incident population, the accumulated number is $\int\dot N_M(t)P_{\rm surv}(t)\,dt$, with $P_{\rm surv}$ the probability of survival to the present; the scaling $F_M\propto L_{\infty,\max}/t$ assumes steady exposure and long-term retention. For light monopoles $\eta-1\propto B_d$. If the field decays as $B(t)=B_{\rm now}e^{(t_{\rm now}-t)/\tau_B}$, the exposure at fixed age $t$ is larger by $(e^{t/\tau_B}-1)/(t/\tau_B)$, which is 1.72 for $t=\tau_B$. If the same field sets the vacuum spin-down from a negligible birth period, the true age is $t=(\tau_B/2)\ln(1+2\tau_c/\tau_B)$; for $\tau_B=\tau_c=333$ Myr this gives 183 Myr and a field-weighted exposure of 244 Myr in units of the present field, so the light-mass bound weakens by $333/244\simeq1.4$. For heavy monopoles, with $\eta\simeq1$, the shorter age alone weakens the bound by 1.8 in this example. These are illustrative histories, not measurements.

We quote the fiducial curve and the weakest sampled bound at each mass:

\begin{table}[h]
\caption{J2144 bounds on $F_M$ [cm$^{-2}$ s$^{-1}$ sr$^{-1}$] for $\langle\sigma v\rangle=3\times10^{-18}$ cm$^3$ s$^{-1}$: fiducial (superconducting core, $\lambda=100$ fm), weakest sampled bound at each mass, and fiducial without the stellar field.}
\label{tab:v4}
\begin{ruledtabular}
\begin{tabular}{lccc}
$m_M$ [GeV] & fiducial & weakest & fiducial, no field\\
\hline
$10^{10}$ & $\FidTen$ & $\ConsTen$ & $\NoBTen$\\
$10^{12}$ & $\FidTwelve$ & $\ConsTwelve$ & $\NoBTwelve$\\
$10^{14}$ & $\FidFourteen$ & $\ConsFourteen$ & $\NoBFourteen$\\
$10^{16}$ & $\FidSixteen$ & $\ConsSixteen$ & $\NoBSixteen$\\
$10^{17}$ & $\FidSeventeen$ & $\ConsSeventeen$ & $\NoBSeventeen$\\
$10^{19}$ & $\FidNineteen$ & $\ConsNineteen$ & $\NoBNineteen$\\
\end{tabular}
\end{ruledtabular}
\end{table}

A captured monopole catalyzes at the rate $\Gamma=n_N(r_M)\langle\sigma v\rangle$ in its proper time, where $n_N=n_n+n_p$ counts only nucleons as targets; in our hyperonic stars the nucleon fraction at the center falls to $\FNmin$ at 2 $M_\odot$. The energy released per event still follows Eq.~\eqref{eq:tk}. The rate per unit coordinate time is $e^{\Phi(r_M)}\Gamma$. With Eq.~\eqref{eq:tk},
\begin{equation}
L_\infty=f\,N_M\,e^{\Phi(r_M)}n_N(r_M)\langle\sigma v\rangle\,\mu_\infty,
\end{equation}
with $N_M=4\pi^2f_sb_{\max}^2F_M\,t$ for a single speed (Eq.~\eqref{eq:capvel} and $\eta$ in general),
and the bound is
\begin{equation}
F_M<\frac{L_{\infty,\max}}{4\pi^2f_sb_{\max}^2\,t\,f\,e^{\Phi(r_M)}n_N(r_M)\langle\sigma v\rangle\,\mu_\infty}.
\label{eq:bound}
\end{equation}
We take $t=333$ Myr, $f=1$ and $\langle\sigma v\rangle=3\times10^{-18}$ cm$^3$ s$^{-1}$. For a single-nucleon Callan-Rubakov cross section $\sigma\propto1/v$, $\sigma v$ is independent of the relative speed; our normalization corresponds to $\sigma_0=10^{-28}$ cm$^2$ in the convention $\sigma v=\sigma_0c$ of Refs.~\cite{FreeseKrasteva1998,Freese1983}, and to $\sigma=10^{-27}$ cm$^2$ at $v=0.1c$ in Ref.~\cite{Mukhopadhyay2026}.

To compare J2144 with the solar Super-Kamiokande result, we evaluate both flux limits at a common incident monopole speed $\beta_M$ and with the same assumed dependence of the cross section on the monopole--target relative speed $\beta_{\rm rel}$. Super-Kamiokande bounds $F_M(\sigma_0/1\,{\rm mb})<6.3\times10^{-24}(\beta_M/10^{-3})^2$ for $\beta_M<10^{-3}$ and $m_M\lesssim10^{17}$ GeV, with the cross section $\sigma=\sigma_0/\beta_{\rm rel}^2$, the solar-core thermal speed $\beta_{\rm rel}=1.7\times10^{-3}$, proton targets, efficient solar capture and a charged-pion branching of 0.5 \cite{SuperK2012}. For a monopole at rest in the degenerate core, the same law gives $\langle\sigma v\rangle=\sigma_0c\,\langle\beta_{\rm rel}^{-1}\rangle$, where for each nucleon species the average over the Fermi sphere is
\begin{equation}
\label{eq:skaverage}\left\langle\frac{1}{\beta}\right\rangle=\frac{3}{p_F^3}\int_0^{p_F}\frac{E}{p}\,p^2dp=\frac{E_F^3-m^{*3}}{p_F^3},
\end{equation}
weighted by the neutron and proton densities. At the centers of our 1.4 $M_\odot$ stars $\langle\beta_{\rm rel}^{-1}\rangle=\InvBeta$; we evaluate it at the central density of each star.

We compare a monoenergetic flux strictly inside the published range: $\beta_M=9\times10^{-4}$, $m_M=10^{17}$ GeV, $v_\star=0$, $\sigma_0=1$ mb and the monopoles at the center. The published solar result gives $\SKlim$ cm$^{-2}$ s$^{-1}$ sr$^{-1}$ there. With the same law per target nucleon and the heating assumptions above, the median of the 34 stellar bounds is $\SKbench$, a factor $\SKgainBench$ lower; if only protons catalyze at this rate coefficient, the median is $\SKbenchP$, a factor $\SKgainBenchP$ lower. The comparison assumes the same $1/\beta_{\rm rel}^2$ law over very different relative speeds and involves two different observables. Our velocity model gives $\beta_M>10^{-3}$ for most monopoles at this mass, outside the range of the published result, so we make no comparison there and do not show the Super-Kamiokande limit in Fig.~2 of the Letter.

Table~\ref{tab:v4} lists the fiducial bound, the weakest sampled bound at each mass and the fiducial bound without the stellar field. The field strengthens the fiducial bound most at the low-mass end, by a factor of about 120 at $10^{10}$ GeV; the difference between the fiducial and field-free columns becomes small near $10^{14}$ GeV. At $10^{17}$ GeV the fiducial bound is two orders of magnitude below that from old millisecond pulsars \cite{Mukhopadhyay2026}, which has a smaller capture normalization (Eq.~\eqref{eq:capture}), a higher luminosity limit and a single monopole speed; it is four orders of magnitude below the PSR 1929+10 bound of Freese, Turner and Schramm \cite{Freese1983}. The extended Parker bound \cite{Adams1993} is $1.2\times10^{-16}(m_M/10^{17}\,{\rm GeV})$ above $m_M=3\times10^{11}\,{\rm GeV}\,(B_0/10^{-11}\,{\rm G})$ and flat at $3\times10^{-22}(B_0/10^{-11}\,{\rm G})$ below, where $B_0$ is the Galactic seed field; both the plateau and the break scale with $B_0$, while the heavy branch does not. For $B_0=10^{-11}$ G, the upper end of the range considered in Ref.~\cite{Adams1993}, our fiducial bound lies below it at all masses, by a factor $\ParkerGainTen$ at $10^{10}$ GeV; the weakest sampled bound lies above the plateau there. At $10^{17}$ GeV every member of the envelope lies below the millisecond-pulsar bound; between $3\times10^{13}$ and $6\times10^{16}$ GeV the weakest members lie above it, by up to a factor of two.

\begin{figure}
\includegraphics[width=\columnwidth]{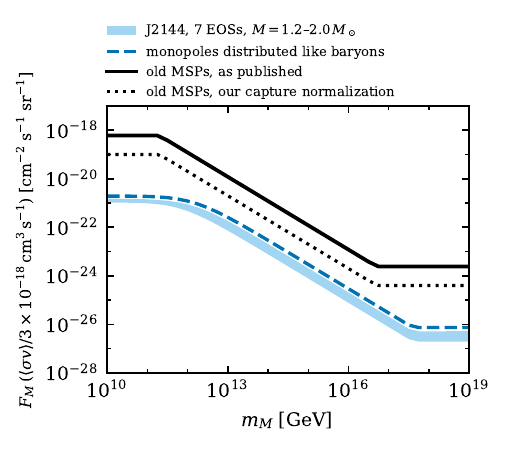}
\caption{J2144 bound for all seven EOSs and $M=1.2$--$2.0\,M_\odot$ (band, conservative inputs, monopoles at the center), with the monopoles distributed like the baryons (dashed), and the millisecond-pulsar bound of Ref.~\cite{Mukhopadhyay2026} as published (solid) and with the capture normalization of Eq.~\eqref{eq:capture} (dotted).}
\label{fig:eosband}
\end{figure}

For a baseline comparison we place the monopoles at the center, as in white dwarfs \cite{FreeseKrasteva1998}. Distributing them like the baryons, weighting $n_N$ and $e^\Phi$ by the proper volume, weakens the bound by $\SpreadFac$ (Fig.~\ref{fig:eosband}). The physical rest position is discussed in Sec.~\ref{sec:model}.

With a single monopole speed, no stellar field and the monopoles at the center, the seven EOSs and five masses change the bound by at most a factor $\EosSpread$ at any monopole mass; with the fiducial residence the spread is larger near $3\times10^{16}$ GeV (Table~\ref{tab:v4}). The luminosity limit varies by only 5\% between stars, and the spread comes from the central density and the capture radius. Table~\ref{tab:v4} includes the velocity distribution, magnetic focusing and the variation in residence models.

Cs\'aki \textit{et al.} find that the vacuum fermion-monopole catalysis channel saturates s-wave unitarity in the hadronic-energy regime \cite{Csaki2026instanton}. As an upper reference we assume unit absorption of a single incident nucleon s wave. For one channel the reaction cross section is $\sigma_l=(\pi/k^2)(2l+1)(1-|S_l|^2)$; for $l=0$ and $S_0=0$, a nucleon of momentum $k$ and energy $E$ in the frame of the monopole has $\sigma v=\pi/kE$. Averaged over a degenerate Fermi sea,
\begin{equation}
\langle\sigma v\rangle_{\rm u}=\frac{3}{k_F^3}\int_0^{k_F}\frac{\pi}{kE}\,k^2dk=\frac{3\pi(E_F-m^*)}{k_F^3},
\end{equation}
weighted by the neutron and proton densities. At the centers of our 1.4 $M_\odot$ stars this is $\UnitRange$ times our normalization $3\times10^{-18}$ cm$^3$ s$^{-1}$, and it is larger at the crust-core interface, where $k_F$ is smaller. This is an upper reference, not an estimate: it assumes that the in-medium nucleon channel saturates unitarity. If unitarity holds only at the level of the quarks, with $k\sim\Lambda_{\rm QCD}$, the reference is close to our normalization. The in-medium rate, including the effects of pairing and of the nucleon self-energies, has not been computed. We keep our normalization in all bounds and quote the rate reach of Sec.~\ref{sec:conclusions} as a function of $\langle\sigma v\rangle$.

For monopoles whose short-range fields activate the electroweak anomaly, monopole-fermion scattering changes baryon and lepton number by $\Delta B=\Delta L\in3\mathbb{Z}$ \cite{Craig2026}. For the same magnetic charge, capture and rest position, if such a process destroys three baryons per event at the rate $n_N\langle\sigma_3v\rangle$ per monopole, Eq.~\eqref{eq:tk} applies to each baryon and the energy at infinity per event is at most $3\mu_\infty$; the leptons produced with $\Delta L=3$ may carry part of it off as neutrinos, which the factor $f$ covers. Every bound above then applies to $3\langle\sigma_3v\rangle$ in place of $\langle\sigma v\rangle$. If the process instead requires three nucleons within the monopole core, its rate scales with a higher power of the density. The nucleon density in the core is 2--5 times nuclear saturation density, so the enhancement over terrestrial targets, where nucleons sit at saturation density inside nuclei, is modest. The rate of this process has not been computed, and we give only this parametrization. Monopoles with a larger magnetic charge are focused, stopped and bound to flux tubes differently, and their capture must be recomputed.

At the luminosity limit of a 1.4 $M_\odot$ SFHo star the surface temperature is $3.7\times10^4$ K. The relation of Gudmundsson, Pethick and Epstein \cite{Gudmundsson1983}, $T_s=0.87\times10^6\,{\rm K}\,g_{14}^{1/4}(T_b/10^8\,{\rm K})^{0.55}$, gives the temperature at the bottom of the envelope, $T_b=\Tb$ K. The relation was derived for $T_s>2\times10^5$ K \cite{YakovlevPethick2004}, so here it is an extrapolation; since $L_\nu\propto T_b^8$, an error of a factor of several in $T_b$ does not change the conclusion below. Modified-Urca emission, $L_\nu\sim10^{40}(T/10^9\,{\rm K})^8$ erg s$^{-1}$ \cite{YakovlevPethick2004}, is then $\sim\Lnu$ erg s$^{-1}$, so the catalysis heat leaves as surface photons. With an order-of-magnitude heat capacity for a core with normal neutrons, $C_V\sim10^{39}(\widetilde T/10^{9}\,{\rm K})$ erg K$^{-1}$ \cite{Ofengeim2017}, and the redshifted internal temperature approximated by $T_b$, the thermal relaxation time $C_VT_b/L$ is $\Trelax$ yr; the estimate depends on the envelope extrapolation and on pairing, and it is much shorter than the age in any case, so the luminosity follows the slowly growing $N_M$ in steady state. Passive cooling predicts a much lower luminosity at this age \cite{Guillot2019}; we conservatively attribute the entire allowed luminosity to catalysis and subtract no other heat source.

At the bound $N_M\simeq10^9$--$10^{10}$ for every mass, since $L_{\infty,\max}$ and the luminosity per monopole are fixed up to the residence factor. Harvey showed that magnetic fields suppress monopole-antimonopole annihilation in a normal core if $B\gtrsim3\times10^2N_M^{1/3}(m_M/10^{16}\,{\rm GeV})^{2/3}$ G \cite{Harvey1984,Mukhopadhyay2026}, which is below $10^8$ G for $m_M=10^{10}$--$10^{19}$ GeV, while the surface dipole of J2144 is $B_d=\Bdip$ G (Eq.~\eqref{eq:dipole}). The criterion refers to the local core field, which the surface dipole does not fix. The rate reach of Sec.~\ref{sec:conclusions} concerns a different population: at the extended Parker flux and $10^{17}$ GeV the star would accumulate $\sim8\times10^{18}$ monopoles before annihilation, and the same criterion requires $\sim3\times10^9$ G. In a superconducting core the monopoles are attached to flux tubes, but the number of tubes alone does not determine the annihilation probability. The catalysis rate at the bound, $\sim10^{30}$ s$^{-1}$, destroys $\sim10^{46}$ nucleons in 333 Myr, a fraction $10^{-11}$ of the star.

We describe the progenitor as an $n=3$ polytrope of mass $M_p$, radius $R_p$ and main-sequence lifetime $\tau_p$. We use approximate zero-age values $(R_p/R_\odot,\tau_p/{\rm Myr})=(3.6,26)$, $(4.3,16)$, $(4.9,11.5)$, $(5.8,8.1)$ and $(6.6,6.7)$ for $M_p=9$, 12, 15, 20 and 25 $M_\odot$ \cite{Schaller1992}. The potential $\Phi_p(r)$ follows from the Lane-Emden density and matches $-M_p/r$ outside. A monopole with speed $v$ at infinity and impact parameter $b$ moves on a Newtonian orbit with radial speed
\begin{equation}
v_r^2(r)=v^2-2\Phi_p(r)-\frac{b^2v^2}{r^2},
\end{equation}
and periastron $r_p$ where $v_r=0$. The energy lost on one passage is
\begin{equation}
\Delta E(b)=2\int_{r_p}^{R_p}\kappa\,\rho(r)\,\frac{v_{\rm tot}(r)}{c}\,\frac{v_{\rm tot}(r)}{v_r(r)}\,dr,
\end{equation}
where $v_{\rm tot}^2=v^2-2\Phi_p$, with the electronic stopping $dE/dx=\kappa\rho\beta$ of a non-degenerate plasma. We evaluate the integral with the substitution $r=r_p+(R_p-r_p)s^2$, which removes the inverse-square-root singularity at $r_p$. A monopole is captured if $\Delta E\ge(\gamma-1)m_M$; the critical impact parameter $b_{\rm crit}$ solves the equality, and for a single speed the progenitor collects
\begin{equation}
N_{\rm MS}=4\pi^2b_{\rm crit}^2F_M\tau_p .
\end{equation}
Replacing $b_{\max}^2$ by $b_{\rm crit}^2$ in the velocity average of Eq.~\eqref{eq:capvel} gives $N_{\rm MS}=4\pi^2\tau_p\langle(\gamma_w/\gamma_u)\,w\,b_{\rm crit}^2(w)\rangle F_M/\langle u\rangle$, with the fiducial $E_G$; we adopt $v_\star=230$ km s$^{-1}$ relative to the halo for the progenitor, a disk-rotation benchmark. Its peculiar motion and the natal kick of the remnant separate the progenitor and present stellar speeds; for a progenitor at rest in the halo the combined bound weakens by 1.1 at $10^{17}$ GeV, but by 7 at $10^{18}$ GeV and 8 at $10^{19}$ GeV, where the slow part of the speed distribution dominates the capture. The velocity average uses 48 speed nodes.

\begin{figure*}
\includegraphics[width=\textwidth]{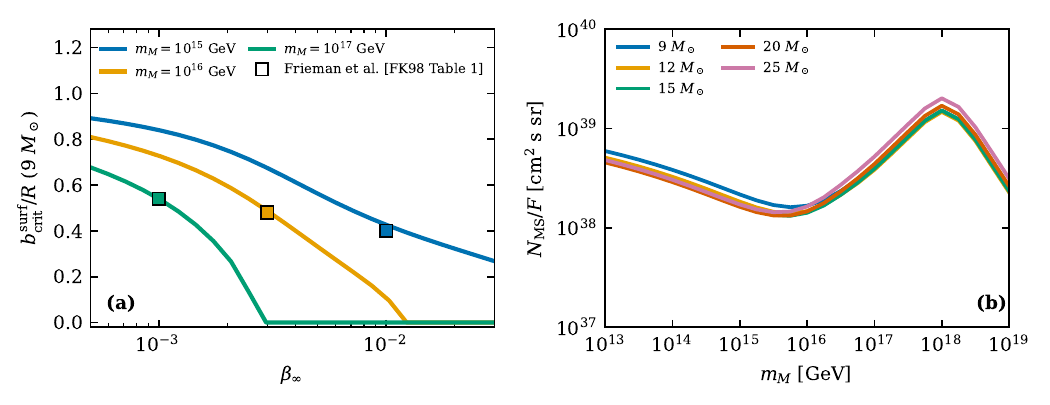}
\caption{(a) Surface critical impact parameter for a 9 $M_\odot$ progenitor versus the speed at infinity, from our model (lines) and from Ref.~\cite{Frieman1988} as tabulated in Ref.~\cite{FreeseKrasteva1998} (squares); the $10^{17}$ GeV point is the calibration. (b) Monopoles captured by the progenitor per unit intensity, with our Galactic velocity model, for five progenitor masses.}
\label{fig:prog}
\end{figure*}

We fix $\kappa$ with one value of Frieman, Freese and Turner \cite{Frieman1988}, the surface critical impact parameter $b_{\rm crit}^{\rm surf}/R_p=0.54$ for $m_M=10^{17}$ GeV, $\beta=10^{-3}$ and $M_p=9\,M_\odot$, as tabulated in Ref.~\cite{FreeseKrasteva1998}, where $b_{\rm crit}^2=(b_{\rm crit}^{\rm surf})^2(1+v_{\rm esc}^2/v^2)$. This gives $\kappa=\Kappa$ GeV cm$^{-1}$ (g cm$^{-3}$)$^{-1}$. Without further adjustment the model gives $b_{\rm crit}^{\rm surf}/R_p=0.49$ at $(10^{16}\,{\rm GeV},3\times10^{-3})$ and $0.43$ at $(10^{15}\,{\rm GeV},10^{-2})$, against 0.48 and 0.40 in Ref.~\cite{Frieman1988}, and $N_{\rm MS}/F_M=6.9\times10^{39}$ cm$^2$ s sr at $10^{17}$ GeV, against $5.2\times10^{39}$ in Ref.~\cite{FreeseKrasteva1998} (Fig.~\ref{fig:prog}).

With the velocity model the progenitor captures $N_{\rm MS}/F_M\sim10^{38}$--$10^{39}$ cm$^2$ s sr between $10^{13}$ and $10^{19}$ GeV, with little dependence on the progenitor mass (Fig.~\ref{fig:prog}), well above the NS exposure across the sampled range: about $6\times10^3$ times at $10^{17}$ GeV and $6\times10^2$ times at $10^{19}$ GeV. Above $10^{18}$ GeV only the slow part of the speed distribution is stopped, and $N_{\rm MS}$ falls. With the fiducial rest position (Sec.~\ref{sec:model}), the bound at $10^{17}$ GeV becomes $\ProgSeventeen$, two orders of magnitude below the PSR 1929+10 bound with progenitor capture \cite{FreeseKrasteva1998}. A single monopole speed gives a bound within a factor two.

These numbers assume, as Frieman, Freese and Turner do, that the monopoles captured on the main sequence sink to the stellar center and survive the later burning stages and the collapse \cite{Frieman1988,FreeseKrasteva1998}; the survival through collapse is an input, not a result. Catalysis in the progenitor core does not remove them. We do not include capture during the post-main-sequence phases, which would add to $N_{\rm MS}$.

\section{Conclusions}
\label{sec:conclusions}

Because Eq.~\eqref{eq:bound} scales as $1/\langle\sigma v\rangle$, the J2144 bound excludes a flux $F_M$ for all $\langle\sigma v\rangle>3\times10^{-18}\,{\rm cm^3\,s^{-1}}\times F_M^{\rm bound}/F_M$. At $10^{17}$ GeV gravity binds a monopole at rest on the repulsive pole in all our static models [Eq.~\eqref{eq:retain}]. Assuming that the accumulated monopoles survive, which also requires that annihilation does not deplete them (Sec.~\ref{sec:results}), then for a flux at the extended Parker bound, $1.2\times10^{-16}(m_M/10^{17}\,{\rm GeV})$ \cite{Adams1993}, and $m_M=10^{17}$ GeV, the excluded rates are $\langle\sigma v\rangle>\ReachFid$ cm$^3$ s$^{-1}$ ($\ReachFidFrac$ of our normalization) for the fiducial bound of Table~\ref{tab:v4}, $\ReachCons$ ($\ReachConsFrac$) for the weakest sampled bound at this mass, and $\ReachProg$ with progenitor capture. 

Raj, Shivanna and Rachh find that the luminosity limit on J2144 can be improved by factors of 7 with JWST-NIRCam, 20 with ELT-MICADO and 180 with TMT-IRIS \cite{Raj2024JWST}. With all other inputs fiducial the bound at $10^{17}$ GeV becomes $\FcJWST$ with JWST and $\FcTMT$ with TMT, and a flux at the extended Parker bound is excluded for catalysis rates above a fraction $\FcTMTreach$ of a strong-interaction rate. An NS of the same structure seen at 2000 K at an age of 1 Gyr would give $\FcOld$ and a fraction $\FcOldreach$.

\bibliography{refs_monopole}